\documentclass[cameraready]{Interspeech27}

\usepackage{xpatch}
\makeatletter
\xpatchcmd{\author}{\author@affiliation,**}{\author@affiliation,*}{}{}
\xpatchcmd{\maketitle}{}{}{}{}
\makeatother
\title{RoboHEARD: An Audio-Visual Dataset for Multi-Speaker\texorpdfstring{\\}{ }Speech Recognition in Real-World Human--Robot Interaction}
\author[affiliation={1}]{Wang}{Xiang}
\author[affiliation={2}]{Fei}{Su}
\author[affiliation={3}]{Peijun}{Yang}
\author[affiliation={2}]{Dong}{Liu}
\author[affiliation={6}]{Guoqing}{Wang}
\renewcommand{\authorsep}{,\protect\\}
\author[affiliation={6}]{Youde}{Liu}
\author[affiliation={5}]{Hui}{Bu}
\author[affiliation={6}]{Xiaoyi}{Qin}
\author[affiliation={6}]{Ruyi}{Gan}
\author[affiliation={6}]{Hao}{Wang}
\author[affiliation={4,1},correspondingauthor]{Ming}{Li}
\address{$^{1}$School of Artificial Intelligence, Wuhan University, Wuhan, China\\
$^{2}$School of Computer Science, Wuhan University, Wuhan, China\\
$^{3}$School of Cyber Science and Engineering, Wuhan University, Wuhan, China\\
$^{4}$School of Artificial Intelligence, The Chinese University of Hong Kong, Shenzhen, China\\
$^{5}$Beijing AISHELL Technology Co., Ltd., Beijing, China\\
$^{6}$X Square Robot, Shenzhen, China}
\email{}

\begin{document}
\nolinenumbers
\maketitle
\begin{abstract}
As service robots gain wider use as home companions and guides, natural human-robot interaction places greater demands on their multimodal perception. However, in real-world interactions, changes in the relative positions of humans and robots, overlapping speech, the robot’s own acoustic echoes and motion noise, and visual occlusion pose significant challenges for multi-speaker speech recognition. Few existing corpora capture the combined effects of these factors. To address this gap, we introduce RoboHEARD, a multi-speaker audio-visual speech recognition dataset for real-world service robot scenarios. Using a six-microphone array and six cameras mounted on a physical robot, we collected 62.75 hours of multimodal Mandarin data involving 91 participants across 314 sessions in two scenarios: home companionship and navigation and shopping assistance. The dataset provides speaker identities, utterance-level start and end timestamps, and transcripts. We further establish a unified evaluation protocol and baseline systems for both offline and streaming settings to jointly assess recognition accuracy, speaker attribution, and real-time responsiveness.
\end{abstract}

\section{Introduction}

With rapid advances in embodied intelligence, mobile service robots are increasingly being deployed in applications such as home companionship, household assistance, and navigation and guidance. In real-world service scenarios, robots need to interact with multiple users while moving and performing tasks. They must therefore integrate information from onboard multimodal sensors to accurately determine \textbf{who spoke when and what they said}. These requirements make multi-speaker audio-visual speech recognition (AVSR) in real-world human--robot interactions an important research problem with significant practical implications.

\suppressfloats[t]
\begin{figure}[t]
  \centering
  \includegraphics[width=.80\linewidth]{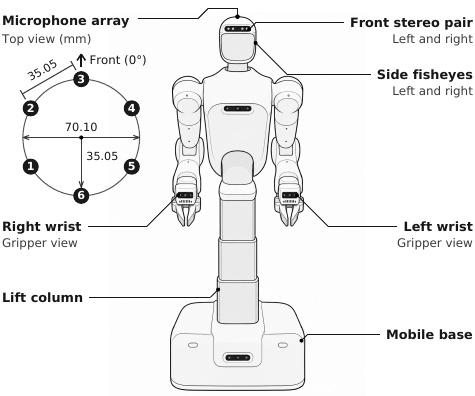}
  \caption{Schematic of the robot's onboard sensors. Four head cameras and two wrist cameras provide six views. The microphone array is mounted horizontally on top of the robot's head. The upper-left inset shows the array from above, with microphones numbered by audio channel (1--6).}
  \label{fig:sensors}
\end{figure}

\begin{figure*}[t]
  \centering
  \includegraphics[width=.7\textwidth]{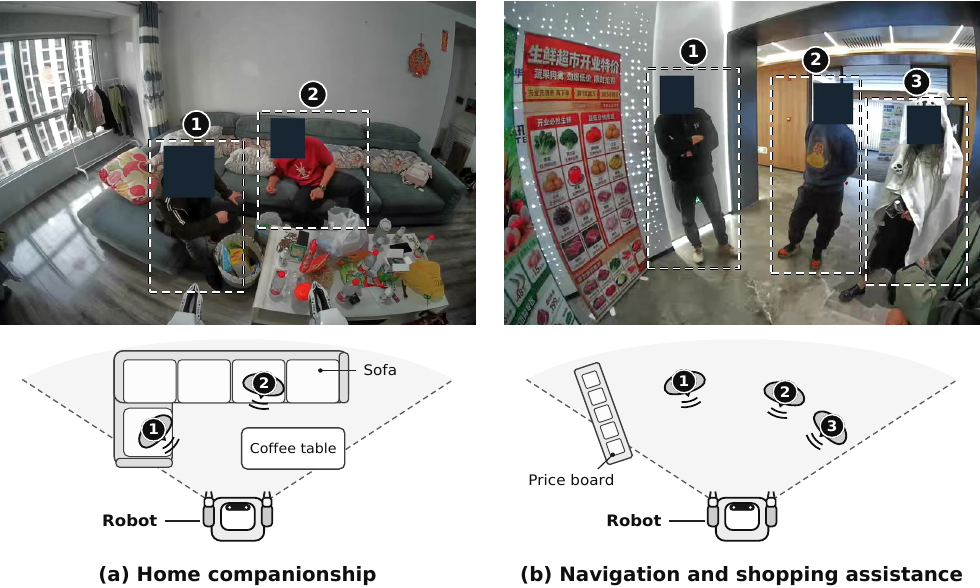}
  \caption{The two recording scenarios in RoboHEARD. Two participants speak in (a) home companionship, and three speak in (b) navigation and shopping assistance. The numbers match each participant in the image from the left camera of the robot's stereo pair (top) to their position in the schematic (bottom).}
  \label{fig:platform}
\end{figure*}

In recent years, speech datasets and benchmarks based on real-world recordings have advanced research on speech perception in complex environments. REAL-TSE~\cite{realtse} and Real-World AVSE~\cite{realavse} address target speaker extraction and audio-visual speech enhancement, respectively, in real acoustic environments. They explore how prior acoustic and visual information can help recover target speech from complex acoustic mixtures. The MISP challenges~\cite{misp21,mispmeeting,misp} have explored multichannel, multimodal speech recognition and speaker diarization in homes and meetings, while NOTSOFAR-1~\cite{notsofar} has further advanced far-field multi-speaker speech recognition in real meetings. Egocentric audio-visual datasets such as EgoCom~\cite{egocom} and EasyCom~\cite{easycom} have also provided valuable resources for studying multi-speaker speech perception in dynamic interactions. However, most existing datasets were recorded using fixed equipment or sensors worn by people. These setups differ considerably from mobile service robots in sensor placement, motion patterns, and modes of interaction. Few publicly available datasets recorded on real mobile service robots jointly capture natural group conversations, the robot's own speech, changing spatial relationships, and visual information from multiple viewpoints.

What distinguishes real-world human--robot interactions from conventional far-field speech recognition and egocentric speech perception settings is that the robot simultaneously serves as a multimodal sensing platform, a conversational participant, and a source of acoustic interference~\cite{challenge}. The interplay among these roles poses challenges for multi-speaker AVSR.

As a \textbf{sensing platform}, the robot encounters constantly changing acoustic propagation paths and viewing conditions as both the robot and the speakers move. These changes make it harder to associate speakers across views and to integrate audio and visual information. As a \textbf{conversational participant}, the robot must continuously track individual speakers and recognize what each says amid frequent speaker changes, interruptions, and overlapping speech. As a \textbf{source of acoustic interference}, the robot generates echoes of its own speech and noise from mechanical motion, both of which can mask human speech, particularly when people and the robot speak simultaneously~\cite{aec,ego}. These factors often occur together in real-world human--robot interactions, further complicating multi-speaker AVSR.

To address these challenges, we introduce RoboHEARD (Robot-centric Embodied Hearing and Dialogue), a dataset and benchmark for multi-speaker AVSR in real-world mobile service robot settings. We selected two representative service scenarios, Home Companionship and Navigation and Shopping Assistance. Using a six-microphone array and six cameras with distinct viewpoints mounted on a physical mobile service robot (Fig.~\ref{fig:sensors}), we collected 62.75 hours of multimodal Mandarin data across 314 interaction sessions involving 91 participants. The recordings capture the changing acoustic conditions, natural group conversations, echoes of the robot's own speech, mechanical motion noise, and multiple camera views encountered during service delivery. Detailed annotations include speaker identities, utterance start and end timestamps, and transcripts, providing a common resource for research on multi-speaker speech recognition, speaker attribution, and multimodal fusion.
\section{The RoboHEARD Dataset}
\subsection{Task Definition}
RoboHEARD formulates multi-speaker audio-visual speech recognition in real-world mobile service robot settings as a joint transcription task~\cite{challenge}. Using audio and video captured by the robot's onboard microphone array and multiple cameras, the system distinguishes human speakers, determines the start and end times of each utterance, and transcribes its content to establish who spoke when and what they said.

Formally, let $\mathbf{X}=\{x_m(t)\}_{m=1}^{M}$ denote the microphone signals, $\mathbf{V}=\{v_k(t)\}_{k=1}^{K}$ the video streams from different viewpoints, and $\mathbf{R}=\{r_l(t)\}_{l=1}^{L}$ the robot's playback reference signals. We define the multi-speaker AVSR task as
\begin{equation}
\widehat{\mathcal{Y}}=f_{\theta}(\mathbf{X},\mathbf{V},\mathbf{R})=\left\{(\hat{s}_i,\hat{t}_i^{\mathrm{on}},\hat{t}_i^{\mathrm{off}},\hat{w}_i)\right\}_{i=1}^{\hat{N}},
\label{eq:task}
\end{equation}
where $f_{\theta}$ is a multimodal speech recognition system with parameters $\theta$, and $\hat{N}$ is the predicted number of utterances. For utterance $i$, $\hat{s}_i$, $\hat{t}_i^{\mathrm{on}}$, $\hat{t}_i^{\mathrm{off}}$, and $\hat{w}_i$ denote the predicted speaker label, start time, end time, and transcript, respectively.

Speaker labels must remain consistent throughout each session. Utterances from different speakers may overlap, and the system must transcribe each speaker separately. Evaluation covers both speech addressed to the robot and conversations among people. When people and the robot speak simultaneously, the system must still transcribe the human speech. The robot's own speech is excluded from the recognition targets.

\subsection{Recording Scenarios}

To capture the perceptual challenges that mobile service robots face in practice, we collected data in two representative service scenarios: home companionship and navigation and shopping assistance. As shown in Fig.~\ref{fig:platform}, participants interacted naturally within predefined scenarios and tasks, with the robot taking part in the conversation as a service provider.

\textbf{Home Companionship.} This scenario recreates how a robot provides daily companionship and assistance with everyday activities in a home. Several participants gather around the robot to engage in casual conversation, seek information, and exchange questions and answers. Participants can initiate conversations with the robot, talk to one another while it responds, ask follow-up questions, or interrupt it. Informal conversations among family members naturally intertwine with human--robot dialogue, giving rise to frequent speaker changes, overlapping speech, and context-dependent interactions. Furniture layout and changes in speaker position and orientation can obscure speakers and hinder far-field recognition.

\textbf{Navigation and Shopping Assistance.} This scenario recreates how a robot guides a group of users, introduces products, and offers shopping advice. The robot continues to interact with participants as it moves. Participants can ask the robot about product features, prices, and locations or discuss products with one another as they follow it. Compared with home companionship, this scenario involves more dynamic spatial relationships and more complex group interactions. The distances, bearings, and relative orientations between the robot and participants change continuously as people cross paths, obstruct one another from view, and hold parallel conversations. The robot's movements also generate mechanical noise.

\subsection{Robotic Platform and Data Acquisition}
We collected the RoboHEARD data using a mobile service robot. All audio and video signals used for evaluation were recorded by the robot's onboard sensors to preserve the acoustic and visual information available to the robot as it moved and interacted with people. Figure~\ref{fig:sensors} shows the sensor layout, and Table~\ref{tab:streams} lists the recording specifications.

\textbf{Audio acquisition.} A uniform circular array of six microphones is mounted on top of the robot's head. The array has a radius of 35.05\,mm, with an angular spacing of $60^\circ$ between adjacent microphones. Microphone~3 is at the front of the array, aligned with the robot's forward direction. Audio is recorded on eight channels at 16\,kHz with 16-bit resolution. The first six channels contain the raw microphone signals. The last two carry independent robot playback reference signals for acoustic echo cancellation.

\textbf{Video acquisition.} Six cameras capture the scene from different viewpoints. A forward-facing stereo pair primarily captures people interacting with the robot in front of it, while fisheye cameras on the left and right sides of the head provide a wider view of the surroundings. A camera on each wrist provides complementary views of the robot's surroundings from distinct positions. Together, these views offer rich visual cues for speaker localization, cross-view association, and audio-visual fusion in dynamic scenes.

\begin{table}[t]
  \centering
  \caption{Audio and video recording specifications for RoboHEARD.}
  \label{tab:streams}
  \footnotesize
  \setlength{\tabcolsep}{2pt}
  \begin{tabular*}{\linewidth}{@{\extracolsep{\fill}}clcc@{}}
    \toprule
    Type & Sensor source & \shortstack{Resolution /\\Sample rate} & \shortstack{Frame rate /\\Channels} \\
    \midrule
    Video & Left head fisheye & $1600\times1300$ & 30 fps \\
    Video & Right head fisheye & $1600\times1300$ & 30 fps \\
    Video & Front stereo, left & $1600\times1300$ & 30 fps \\
    Video & Front stereo, right & $1600\times1300$ & 30 fps \\
    Video & Left wrist camera & $1600\times1300$ & 30 fps \\
    Video & Right wrist camera & $1600\times1300$ & 30 fps \\
    \midrule
    Audio & Head microphone array & 16 kHz & 6 channels \\
    Audio & Robot playback references & 16 kHz & 2 channels \\
    \bottomrule
  \end{tabular*}
\end{table}

\subsection{Data Processing and Annotation}
The robot's own speech can substantially interfere with the perception of human speech. We therefore use the robot's playback reference signals to perform acoustic echo cancellation (AEC) on all six microphone channels. We provide both the original multichannel recordings and their echo-cancelled counterparts to support research on different acoustic front ends and speech recognition methods.

RoboHEARD provides detailed utterance-level annotations of speaker identity and speech content. Each utterance is annotated with a speaker label, start and end timestamps, and a transcript. Separate annotation tiers for individual speakers preserve the timing of overlapping speech, both among people and between people and the robot. The robot's own speech is annotated on a dedicated tier to support analyses of human--robot interaction and speech overlap.

\subsection{Dataset Composition}
RoboHEARD comprises 62.75 hours of multimodal Mandarin interaction across 314 recording sessions involving 91 participants, with 82,662 annotated human utterances. Each session includes a complete multichannel audio recording and six synchronized video streams. The median session duration is 11.1 minutes. The training, development, and test sets are speaker-disjoint to assess how well systems generalize to unseen speakers. Table~\ref{tab:corpus} summarizes the dataset statistics.

\begin{table}[t]
  \centering
  \caption{RoboHEARD dataset statistics.}
  \label{tab:corpus}
  \begin{tabular*}{\linewidth}{@{\extracolsep{\fill}}lrrrr@{}}
    \toprule
    \textbf{Split} & \textbf{Sessions} & \textbf{Hours} & \textbf{Speakers} & \textbf{Utterances} \\
    \midrule
    Train & 163 & 29.94 & 48 & 33,253 \\
    Dev   & 47  & 10.20 & 13 & 18,823 \\
    Test  & 104 & 22.61 & 30 & 30,586 \\
    \midrule
    \textbf{Total} & \textbf{314} & \textbf{62.75} & \textbf{91} & \textbf{82,662} \\
    \bottomrule
  \end{tabular*}
\end{table}

In the development set, each home companionship session involves 2--4 human participants, while each navigation and shopping assistance session involves 5--8.
\section{Dataset Analysis}
\subsection{Human--Human Speech Overlap}
We define human speech time as the union of all intervals in which at least one person speaks, totaling 43.90\,h. As shown in Table~\ref{tab:activity}, two or more people spoke simultaneously during 34.3\% of this time. Including the robot as a speaker raises the overall overlap rate to 45.5\%.

\begin{figure}[t]
  \centering
  \includegraphics[width=\linewidth]{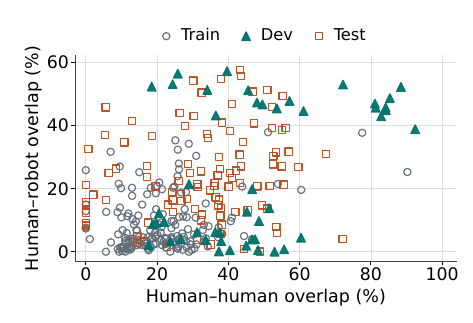}
  \caption{Speech overlap by split. Each point represents one session. Both axes express overlap as a fraction of human speech time. Intervals with multiple people speaking over the robot count towards both axes.}
  \label{fig:overlap}
\end{figure}
\begin{table}[t]
  \centering
  \caption{Human speech time (\%) by concurrent human speaker count and robot speech activity.}
  \label{tab:activity}
  \footnotesize\setlength{\tabcolsep}{2pt}
  \begin{tabular*}{\linewidth}{@{\extracolsep{\fill}}lrrrrr@{}}
    \toprule
    & \multicolumn{2}{c}{Robot silent} & \multicolumn{2}{c}{Robot speaking} & Overall \\
    \cmidrule(lr){2-3}\cmidrule(l){4-5}
    Split & 1 spk. & $\geq$2 spk. & 1 spk. & $\geq$2 spk. & Overlap \\
    \midrule
    Train & 69.6 & 21.7 & 6.6 & 2.0 & 30.4 \\
    Dev   & 35.1 & 35.9 & 12.9 & 16.2 & 64.9 \\
    Test  & 44.7 & 30.8 & 16.4 & 8.1 & 55.3 \\
    All   & 54.5 & 27.5 & 11.2 & 6.8 & 45.5 \\
    \bottomrule
  \end{tabular*}
\end{table}

Figure~\ref{fig:overlap} shows the distribution of session-level overlap rates across the three splits. Human--human overlap accounted for 23.78\%, 52.05\%, and 38.93\% of human speech time in the training, development, and test sets, respectively. Frequent overlap makes it harder to separate and transcribe individual voices and attribute speech to the correct speaker.

\subsection{Human--Robot Speech Overlap}
As a conversational participant, the robot is also a major source of acoustic interference. Human and robot speech overlapped for 7.88\,h, accounting for 18.0\% of human speech time and 48.7\% of the robot's 16.19\,h of speech. The robot spoke during 8.65\%, 29.07\%, and 24.51\% of human speech time in the training, development, and test sets, respectively.

During 37.9\% (2.99\,h) of human--robot overlap, at least two people spoke simultaneously. Even perfect cancellation of the robot's echo would therefore leave substantial overlap among human voices, posing challenges for speech separation, speaker attribution, and multimodal fusion.
\section{Baseline Systems and Experiments}
\label{sec:baselines}
\begin{figure}[t]
\centering
\definecolor{offblue}{HTML}{205895}
\definecolor{livegreen}{HTML}{00736B}
\definecolor{slateink}{HTML}{263D52}
\resizebox{.91\linewidth}{!}{%
\begin{tikzpicture}[x=1mm,y=1mm,font=\sffamily\footnotesize,text=slateink,
 block/.style={rounded corners=1pt,minimum width=35mm,minimum height=5.2mm,inner sep=1pt,draw=#1!75,fill=#1!7},
 flow/.style={->,>=stealth,line width=.48pt,draw=#1},
 bypass/.style={flow=#1,rounded corners=1.3pt}]
\node[block=slateink,minimum width=74mm,fill=slateink,text=white] (in) at (0,0) {\bfseries Six-channel audio after AEC};
\node[block=offblue] (a) at (-19.5,-9.5) {WPE + ODAS};
\node[block=livegreen] (b) at (19.5,-9.5) {Online ODAS};
\draw[flow=offblue] (-19.5,-2.6) -- node[right,text=offblue,font=\sffamily\scriptsize\bfseries]{OFFLINE} (a.north);
\draw[flow=livegreen] (19.5,-2.6) -- node[right,text=livegreen,font=\sffamily\scriptsize\bfseries]{STREAMING} (b.north);
\node[block=offblue] (d) at (-19.5,-17.5) {Nemotron diarization};
\node[block=livegreen] (n) at (19.5,-17.5) {Nemotron (1.12\,s)};
\node[block=offblue] (g) at (-19.5,-25.5) {Guided source separation};
\node[block=livegreen] (r) at (19.5,-25.5) {Speaker-based routing};
\node[block=offblue] (q) at (-19.5,-33.5) {Qwen3-ASR-1.7B};
\node[block=livegreen] (p) at (19.5,-33.5) {Streaming Paraformer};
\node[block=offblue,fill=offblue,text=white] (l) at (-19.5,-41.5) {Full-session transcript};
\node[block=livegreen,fill=livegreen,text=white] (t) at (19.5,-41.5) {Transcript updates};
\foreach \src/\dst in {a/d,d/g,g/q,q/l}{\draw[flow=offblue] (\src.south) -- (\dst.north);}
\foreach \src/\dst in {b/n,n/r,r/p,p/t}{\draw[flow=livegreen] (\src.south) -- (\dst.north);}
\draw[bypass=offblue] (in.west) -- (-40,0) |- (g.west);
\draw[bypass=livegreen] (b.east) -- (40,-9.5) |- (r.east);
\end{tikzpicture}}
\caption{Offline and streaming baselines. The outer arrows carry six-channel audio to GSS (left) and ODAS tracks to the speaker router (right).}
\label{fig:systems}
\end{figure}
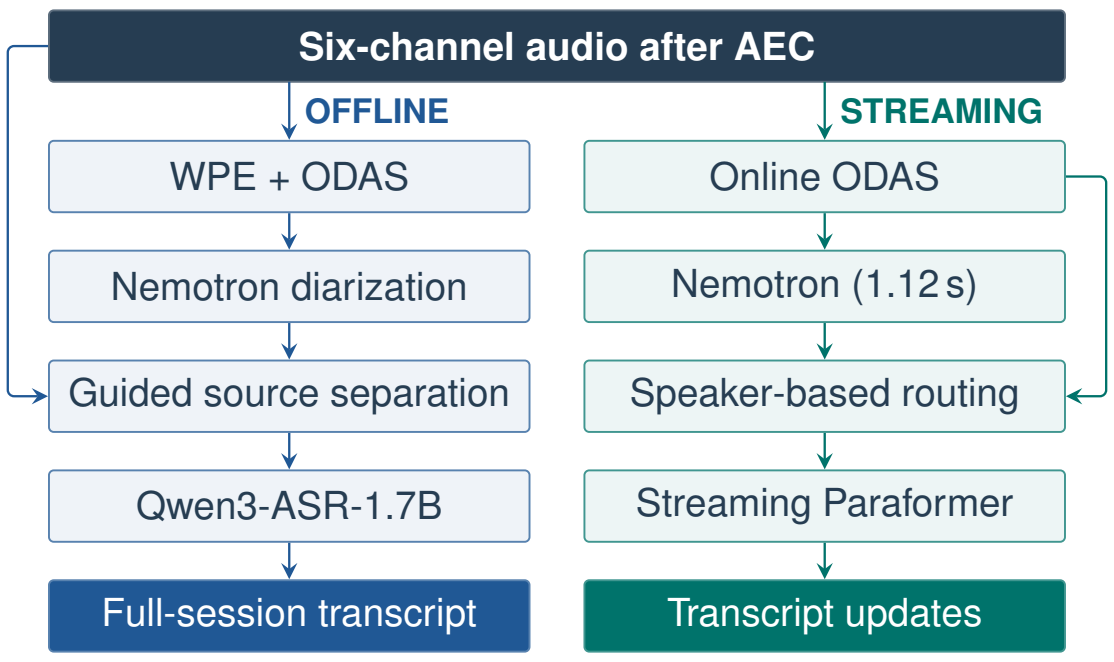

We developed two audio-only baselines for RoboHEARD, one offline and one streaming (Fig.~\ref{fig:systems})~\cite{protocol}.\footnote{Baseline systems and evaluation code: \urlstyle{same}\url{https://github.com/robohead-smiip/robohead_baseline}}

\subsection{Baseline Systems}
\textbf{Offline.} The system has access to the full session. It applies weighted prediction error dereverberation~\cite{wpe} and ODAS spatial processing~\cite{odas} before Nemotron speaker diarization~\cite{nemotron}. Guided source separation (GSS)~\cite{gss} uses the estimated activity of each speaker to separate the six-channel mixture. Qwen3-ASR-1.7B~\cite{qwen3} transcribes each output independently.

We split the training set into 135 sessions for fine-tuning and 28 for validation, with no speakers in common. We fine-tune the recognizer on segments of up to 20\,s. GSS uses reference activity for training and predicted activity for evaluation. We select the checkpoint with the lowest validation tcpCER.

\textbf{Streaming.} ODAS processes incoming audio, and Nemotron updates speaker activity in 1.12\,s chunks. Streaming Paraformer~\cite{paraformer} decodes incrementally without future audio.

\subsection{Evaluation Protocol and Metrics}
Both tracks score only human speech using MeetEval's time-constrained minimum-permutation character error rate (tcpCER), with per-session speaker matching and a 5\,s collar~\cite{meeteval,protocol}.

The baseline evaluator replays each session in real time in 100\,ms packets~\cite{protocol}. Endpointing delay (ED) runs from the scheduled end of playback to final output. Time to first stable token (TTFST) runs from the first speech onset determined by forced alignment until the first normalized character permanently matches the final transcript. Session-level 95th percentiles must not exceed 1.5\,s (ED) and 4.5\,s (TTFST) on one RTX 5090~\cite{challenge}.
\subsection{Results and Analysis}
\begin{table}[t]
  \centering
  \caption{Audio-only baselines on RoboHEARD. Dev~\cite{protocol} and Test report tcpCER (\%). ED and TTFST are 95th-percentile delays (s) on Dev.}
  \label{tab:asr}
  \footnotesize\setlength{\tabcolsep}{2pt}
  \begin{tabular*}{\linewidth}{@{\extracolsep{\fill}}llrrrr@{}}
    \toprule
    Mode & ASR model & Dev & Test & ED & TTFST \\
    \midrule
    Offline & Qwen3-ASR-1.7B & 67.19 & --- & --- & --- \\
            & + fine-tuning & \textbf{63.36} & \textbf{64.40} & --- & --- \\
    Streaming & Paraformer & 81.65 & 82.25 & 0.538 & 4.099 \\
    \bottomrule
  \end{tabular*}
\end{table}

With source separation held fixed, fine-tuning Qwen3-ASR reduced development tcpCER from 67.19\% to 63.36\%, a 5.70\% relative reduction (Table~\ref{tab:asr}). The streaming baseline met both latency limits on Dev, with 95th-percentile ED and TTFST of 0.538\,s and 4.099\,s, respectively.

On Test, the official offline and streaming baselines achieved tcpCERs of 64.40\% and 82.25\%, respectively. Because the systems also differ in source separation and recognition architecture, the 17.85-point gap cannot be attributed solely to limited future context. Both error rates motivate investigating whether complementary camera views can improve speaker attribution during overlap.
\section{Conclusion}
RoboHEARD comprises 314 real-world human--robot interactions totaling 62.75 hours. In these sessions, the mobile robot serves as a sensing platform, a conversation partner, and a source of acoustic interference. Speaker labels, utterance timestamps, and transcripts support joint evaluation of who said what and when. The offline and streaming audio-only baselines yield test tcpCERs of 64.40\% and 82.25\%, respectively. The streaming system meets both latency limits on the development set. By capturing real-world multi-party human--robot interactions through the onboard sensors of a physical mobile robot, RoboHEARD aims to advance research and practical applications in multi-speaker speech recognition, speaker attribution, and multimodal fusion.

\clearpage

\bibliographystyle{IEEEtran}
\bibliography{mybib}
\end{document}